\documentclass[11pt]{article}
\usepackage[letterpaper,margin=1in]{geometry}
\usepackage[T1]{fontenc}
\usepackage{lmodern,microtype}
\usepackage{amsmath,amssymb,amsthm}
\usepackage{thmtools,graphicx,flafter}
\usepackage{xurl}
\usepackage[hypertexnames=false,colorlinks=true,linkcolor=black,citecolor=black,urlcolor=blue]{hyperref}
\usepackage{accsupp}
\usepackage[nameinlink,noabbrev]{cleveref}

\declaretheorem[numberwithin=section,name=Theorem]{theorem}
\declaretheorem[sibling=theorem,name=Lemma]{lemma}
\declaretheorem[sibling=theorem,name=Observation]{observation}
\crefname{observation}{observation}{observations}
\Crefname{observation}{Observation}{Observations}
\newcommand{\figurewithalt}[2]{%
  \BeginAccSupp{method=pdfstringdef,Alt={#2}}%
  \includegraphics{#1}%
  \EndAccSupp{}}
\newcommand{\doi}[1]{\href{https://doi.org/\detokenize{#1}}{\nolinkurl{https://doi.org/#1}}}
\newcommand{\R}{\mathcal R}
\newcommand{\B}{\mathcal B}
\newcommand{\Bfamily}{\mathcal B}
\newcommand{\Sfamily}{\mathcal S}
\newcommand{\Hcal}{\mathcal H}
\newcommand{\Ecal}{\mathcal E}
\newcommand{\Rtwo}{\mathbb R^2}
\newcommand{\interior}{\operatorname{int}}
\newcommand{\hide}[1]{}
\hypersetup{pdftitle={Near-Linear-Time Plane Intersection Supports for Non-Piercing Axis-Parallel Rectangles},
  pdfauthor={Suryendu Dalal and Rajiv Raman}}

\title{Near-Linear-Time Plane Intersection Supports for Non-Piercing Axis-Parallel Rectangles}
\author{Suryendu Dalal\textsuperscript{1,2} \qquad Rajiv Raman\textsuperscript{1}\\[.5em]
  {\small \textsuperscript{1}Indraprastha Institute of Information Technology Delhi, New Delhi, India}\\
  {\small \textsuperscript{2}University of Petroleum and Energy Studies, Dehradun, India}\\
  {\small \texttt{\{suryendud,rajiv\}@iiitd.ac.in}}\\
  {\small Corresponding author: Rajiv Raman \quad
    \href{https://orcid.org/0009-0000-8013-9421}{ORCID 0009-0000-8013-9421}}}
\date{}

\begin{document}
\maketitle
\begin{abstract}
Let $P$ be a set of points in the plane and let $\mathcal{R}$ be a set of axis-parallel
rectangles that are \emph{non-piercing}, i.e., for any two rectangles $R,R'\in\mathcal{R}$,
each of $R\setminus R'$ and $R'\setminus R$ is empty or path-connected.
A \emph{primal support} is a graph $G$ on $P$ such that for each
$R\in\mathcal{R}$ with $P\cap R\ne\varnothing$, the graph $G[P\cap R]$ is connected.
Pal et al. (ISAAC 2024) gave a near-linear time algorithm to construct such a planar primal support, but left
open the question of a fast algorithm to construct a \emph{dual support},
i.e., a graph $G^*$ on $\mathcal{R}$ such that for each $p\in P$ with $\mathcal{R}_p\ne\varnothing$, the induced
graph $G^*[\mathcal{R}_p]$ is connected, where $\mathcal{R}_p=\{R\in\mathcal{R}:p\in R\}$.

The first result we prove is an $O(n\log^2 n)$-time algorithm to construct
a planar dual support for a set $P$ of points and a set $\mathcal{R}$ of non-piercing
rectangles in general position, where $n=|\mathcal{R}|$.

We also study a common generalization
of the primal and dual supports, namely an \emph{intersection support}.
Let $\mathcal{R}$ and $\mathcal{B}$ be two families of axis-parallel rectangles in
combined general position, each separately non-piercing.
Their intersection hypergraph has vertex set $\mathcal{B}$ and, for every
$R\in\mathcal{R}$, the hyperedge $\mathcal{B}_R=\{B\in\mathcal{B}:R\cap B\ne\emptyset\}$. An intersection
support is a graph $\tilde{G}$ on $\mathcal{B}$ such that for each $R\in\mathcal{R}$ with $\mathcal{B}_R\ne\varnothing$,
the induced graph $\tilde{G}[\mathcal{B}_R]$ is connected.
The second result we present is an $O(N\log^3 N)$-time algorithm
to construct a planar intersection support for two families $\mathcal{R},\mathcal{B}$ of
non-piercing rectangles, where $N=|\mathcal{R}|+|\mathcal{B}|$.
\end{abstract}

\section{Introduction}
A hypergraph $\Hcal=(V,\Ecal)$ consists of a set $V$ and a collection $\Ecal$
of subsets of $V$. We call such a hypergraph the \emph{primal hypergraph}
to distinguish it from its \emph{dual hypergraph} $(\Ecal, \{E_v\}_{v\in V})$, where
$E_v=\{E\in\Ecal: E\ni v\}$.
We identify
repeated hyperedges, so a finite vertex set already implies that the
set of distinct hyperedges is finite.

For a hypergraph $\Hcal=(V,\Ecal)$,
a \emph{support} is a graph $G$
on $V$ such that $G[H]$ is connected for every nonempty $H\in\Ecal$.
A support is planar if its underlying graph is planar, and it is plane
when an embedding is part of the output. Supports arise in geometric
approximation and hypergraph visualization
\cite{buchin2011,ramanray2020}. Planar supports and related locality
graphs are used in approximation schemes for geometric
packing and covering \cite{mustafaray2010,basuroy2018}. Supports also
give hypergraph-coloring results \cite{keszegh2020}. Raman and Singh
\cite{ramansingh2026} develop these packing, covering, and coloring
applications for supports in graphs of bounded genus.

Supports also arise in VLSI planarization and communication-network design,
including publish--subscribe overlays in which the subscribers to each topic
must induce a connected subgraph; see Raman and Singh~\cite{ramansingh2026}.
Buchin et al.~\cite{buchin2011} explain their role in subdivision
drawings, including vertex-based Venn and concrete Euler diagrams: each
vertex is represented by a face, and the faces of each hyperedge form a
connected region. These applications require an explicit support to draw
or realize as a network.

Let $\mathcal{R}$ be a family of rectangles and let $P$ be a set of points.
They define two hypergraphs: the \emph{primal hypergraph}
$(P,\{P\cap R:R\in\R\})$, whose vertices are the points of $P$, and
whose hyperedges are the intersections $P\cap R$. In the \emph{dual hypergraph} $(\R,\{\R_p\}_{p\in P})$,
the rectangles are the vertices and each $p\in P$ defines a hyperedge consisting
of all the rectangles in $\R$ containing it.
A common generalization of the two hypergraphs is the \emph{intersection
hypergraph}. Let $\R$ be a family of red rectangles and $\Bfamily$ a family of
blue rectangles.  The \emph{intersection hypergraph} has vertex set
$\Bfamily$ and, for every $R\in\R$, the hyperedge
$
                 \Bfamily_R=\{B\in\Bfamily:B\cap R\ne\emptyset\}
$.
We assume that each color is separately non-piercing: each of the two set
differences of every same-color pair is empty or path connected.  Rectangles of
different colors may pierce one another. Allowing the blue objects to be points gives the primal
hypergraph; allowing the red objects to be points gives the dual
hypergraph.

Without the non-piercing assumption, supports may require quadratically
many edges in the number of blue rectangles. Arrange $m$ disjoint thin horizontal blue rectangles and $m$
disjoint thin vertical blue rectangles as a grid, and place a tiny red
rectangle inside each of the $m^2$ crossings. The red rectangles are pairwise
disjoint, and a small perturbation ensures combined general position.
Each red range consists of exactly one horizontal and one vertical blue
rectangle, so every support contains $K_{m,m}$, forcing
$m^2=\Omega(|\Bfamily|^2)$ edges and excluding planarity for $m\ge3$. 

Raman and Ray proved that the intersection hypergraph of two non-piercing
families of planar regions has a planar support, with a construction
polynomial in the input and its arrangement complexity
\cite{ramanray2020}. In general position, the
boundaries of two non-piercing rectangles cross at most twice, so a non-piercing
rectangle family is a pseudodisk family and its union boundary has linear
complexity~\cite{kedem1986union}. Its full arrangement can still be quadratic,
as seen by taking small diagonal translates of a square.

Pal et al.~\cite{pal2024} gave a near-linear algorithm to construct a primal support
for a set of non-piercing rectangles and points.
In Section~6 of their full version, the authors asked if such a fast (sub-quadratic) algorithm exists for constructing the dual or intersection support.
Although the support has only linearly many edges, the arrangement and the red-blue
incidence relation can be quadratic. The challenge is to construct the support without
enumerating either. We give near-linear-time algorithms for both dual and intersection
supports, answering the two construction questions posed by Pal et al.

\begin{theorem}
\label{thm:main}
Let $\R$ be a non-piercing family of $n$ axis-parallel rectangles in the
plane, in general position.  A plane dual support for $\R$ can be computed
in $O(n\log^2 n)$ time using $O(n)$ space.
\end{theorem}

\begin{theorem}
\label{thm:intersection-main}
Let $\R$ and $\Bfamily$ be two families of axis-parallel
rectangles in combined general position, each separately non-piercing,
and put $N=|\R|+|\Bfamily|$.  A plane support for their
intersection hypergraph can be computed in $O(N\log^3 N)$ time using
$O(N\log N)$ space.
\end{theorem}

\smallskip\noindent{\bf Our Techniques.} The algorithms to construct a support use a plane sweep with a vertical line. For the dual construction, we construct
\emph{stubs}, the part of a rectangle not contained in the union of its predecessors.
We use the contact graph of these stubs to construct a support. To make the whole thing work in near-linear time, we maintain the sweep frontier with a segment tree.
Our algorithm for the construction of the intersection support uses both the
dual support algorithm, as well as the primal support algorithm of
Pal et al.~\cite{pal2024}.

\smallskip\noindent{\bf Related Work.}
Non-piercing regions include pseudodisks and admit local-search
approximation schemes for several packing and covering problems~\cite{basuroy2018}.
For points and non-piercing regions, planar supports give
linear \emph{shallow-cell complexity} at each fixed depth. This gives
constant-factor approximations for weighted set cover by quasi-uniform
sampling~\cite{ChanGKS12,Varadarajan10}.

A higher-dimensional analogue of non-piercing rectangles requires that,
for every intersecting pair of axis-parallel boxes, one contains a corner
of the other. Chudnovsky, Spirkl, and Zerbib~\cite{chudnovsky2018boxes}
proved that these families in fixed dimension $d$ can be pierced by
$O_d(\nu\log\log\nu)$ points, where $\nu$ is the maximum number of
pairwise disjoint boxes. For rectangles, the corner condition is
equivalent to non-piercing.

Spatial variants seek short plane
drawings on prescribed vertex locations~\cite{castermans2019}.
For abstract hypergraphs, Buchin et al.~\cite{buchin2011} gave a
polynomial-time algorithm for tree supports with prescribed degree
bounds and proved that recognizing $2$-outerplanar supports is
NP-complete. Brandes et al.~\cite{brandes2011blocks} gave polynomial-time
recognition and construction algorithms for cactus supports and, for
hypergraphs closed under intersections and differences, for outerplanar
and planar supports.

\noindent\textbf{AI usage.} The authors used OpenAI's Codex and Google's Gemini to help write
initial drafts of the paper from proof sketches, literature search,
as well as checking the paper for correctness and comments. Codex also
assisted with the revision. The authors, however, take full responsibility
for the results herein.

\noindent\textbf{Organization.} After setting notation and definitions in \Cref{sec:prelim},
we give the dual-support construction and its correctness proof in
\Cref{sec:dualSupport}, followed by the intersection-support construction
in \Cref{sec:intersection-extension}. \Cref{sec:implementation} gives a
sketch of the implementation. In this paper we give proof sketches.
The full version will contain all the proofs.

\section{Preliminaries}
\label{sec:prelim}

For the graphs we construct, we denote the primal support by $G$ and the dual support by $G^*$.
The intersection support is denoted $\tilde{G}$. In the intersection setting
the red and blue families are denoted by $\R$ and $\Bfamily$, with
$N=|\R|+|\Bfamily|$. In the dual setting, we use $n$ to denote the number of rectangles.
We overload notation and use the same name also for the embedding of the corresponding graphs.
For a subset $H$ of vertices of $G$, $G[H]$ denotes the induced graph of $H$ in $G$.

An axis-parallel rectangle $R$ in the plane is denoted
$
 R=[x_\ell(R),x_r(R)]\times[y_b(R),y_t(R)]
$.
We abbreviate these four coordinates by $\ell_R,r_R,b_R,t_R$, respectively.
We use $X(R)=[\ell_R,r_R]$ and $Y(R)=[b_R,t_R]$, to denote the projection
of $R$ on the $x$-axis and $y$-axis, respectively.
We use $\partial R$ to denote the boundary of a rectangle.
Throughout the paper, rectangles are closed and have positive width
and height. We assume general position: all vertical-side coordinates
are pairwise distinct, and all horizontal-side coordinates are pairwise
distinct. In particular, no rectangle vertex lies on another rectangle's
boundary, and at most two rectangle boundaries pass through any point.
For two colored families, combined general position means that these
conditions hold for their union. A finite point set $P$ is in \emph{general position} if its
$x$-coordinates are pairwise distinct and its $y$-coordinates are
pairwise distinct. We say that $P$ and a rectangle family $\mathcal F$
are in \emph{combined general position} if both are in general
position, no $x$-coordinate of a point of $P$ equals a vertical-side
coordinate of $\mathcal F$, and no $y$-coordinate equals a
horizontal-side coordinate of $\mathcal F$. For a point set and two colored rectangle families, we apply this
definition to the union of the rectangle families.

\noindent\textbf{Integer coordinates.} We can pre-process the input in $O(N\log N)$ time so that, for a sufficiently large $c\in\mathbb{N}$,
the rectangle sides are integers whose projections on either axis have consecutive
gaps at least $c$, where $N$ is the number of rectangles.

\noindent\textbf{Ordering.} We label the rectangles in increasing order of their left end-points, \emph{viz.,}
$R_1, R_2,\ldots, R_n$ s.t. $i<j\Leftrightarrow \ell_{R_i} <\ell_{R_j}$.

\smallskip\noindent{\bf Non-piercing.}
Two rectangles $R$ and $R'$ are \emph{non-piercing} if each of
$R\setminus R'$ and $R'\setminus R$ is empty or path connected.
A family is non-piercing if they are pairwise non-piercing.
For rectangles in general position, this has the following elementary
characterization.

\begin{observation}[Non-piercing rectangles]
\label{obs:opposite-nesting}
Two rectangles $A,B$ are non-piercing if and only if they are disjoint
or at least one vertex of one rectangle lies in the other.
Equivalently, an intersecting pair is non-piercing exactly when neither
of the following opposite nestings occurs:
$X(A)\subset\interior X(B)$ and $Y(B)\subset\interior Y(A)$,
or $X(B)\subset\interior X(A)$ and $Y(A)\subset\interior Y(B)$.
\end{observation}

The open cells of the arrangement are the connected components of
$\Rtwo\setminus\bigcup_{R\in\R}\partial R$. All points in an open
cell belong to the same rectangles. We denote by
$\R(p)=\{R\in\R:p\in R\}$, the rectangles in $\R$ containing $p$.
At a boundary point $p$, move a sufficiently small distance into the incident
rectangle, choosing its inward quadrant at a corner. At a crossing the two
inward half-planes have a common open quadrant. All other memberships stay
fixed, so every range $\R(p)$ has an open-cell representative.

\smallskip\noindent{\bf Owner and Stub.}
For a point $q$ in the union, its \emph{owner} is the first rectangle in this
order that contains it. The open \emph{stub} of $R_i$ is
$
 E_i=\interior R_i\setminus\bigcup_{k<i}R_k
$. It is possible that $R_i\subseteq \bigcup_{k<i} R_k$ in which case $E_i=\emptyset$.
If $R_i$ is the owner of a point $p$, then $R_i$ is the leftmost rectangle that
contains $p$. An open-cell representative of $\R(p)$ belongs to $E_i$, so $E_i\ne\emptyset$. Note that the non-empty open stubs $E_i$ are pairwise disjoint.
Every open arrangement cell inside the union lies in exactly one
stub, namely that of its owner.
When the family is containment-free and non-piercing, each nonempty
stub is the interior of a simple orthogonal polygon, and its boundary
vertices use input side coordinates.

\smallskip\noindent{\bf Contact graph.}
Two pairwise disjoint open regions are said to \emph{touch} if
their closures share an arc of positive length.
For a finite family of bounded, connected, open polygonal regions
with pairwise disjoint interiors, its \emph{contact graph} has one vertex per region.
Two distinct vertices are adjacent if and only if they touch.

\begin{lemma}
\label{lem:touching}
The contact graph of a finite family of bounded, connected, open
polygonal regions with pairwise disjoint interiors is planar.
\end{lemma}

\noindent\textbf{Primal supports and `L'-drawings.} Let $P$ be a set of points in the plane.
An \emph{`L'-drawing} is a drawing of a plane graph on $P$ with
all edges of the following type: for any edge $pq$ with $p_x<q_x$, the edge
consists of a horizontal segment from $p$ to the point $(q_x,p_y)$
followed by a vertical segment from $(q_x,p_y)$ to $q$.
Incident edges may share part of an arm. An edge $pq$ is \emph{Delaunay} if the
interior of the axis-parallel rectangle with opposite corners $p,q$ contains no point of $P$.
An edge in an `L'-drawing with respect to a set $\R$ of rectangles
is \emph{valid} if it neither crosses another edge transversely
nor \emph{discretely pierces} any rectangle in $\R$. An edge $e$
discretely pierces an $R\in\R$ if $R\setminus e$
consists of two components, each containing a point of $P$.
Pal et al.~\cite{pal2024} proved that any set $P$ of $n$
points and a set $\R$ of $m$ non-piercing rectangles
admits an `L'-drawing of a planar support with valid Delaunay edges.

\begin{theorem}[Pal et al.~\cite{pal2024}]
\label{thm:primal-pal}
For $n\ge 2$ points and $m\ge 2$ non-piercing axis-parallel rectangles in general
position, a plane primal support can be constructed in
$O(n\log^2 n+(n+m)\log m)$ time.
\end{theorem}

\section{Constructing a Dual Support: Proof of Theorem~\ref{thm:main}}
\label{sec:dualSupport}
Let $\R$ be a set of non-piercing rectangles and let $P$ be a set of points.
In this section, we construct a plane dual support.
In fact, we construct one support for $P=\mathbb{R}^2$.
This clearly implies the result for every specified point set $P$.

Our algorithm is simple: Process the rectangles in order of their left sides,
including contained rectangles. At a rectangle, remove the union of its predecessors to obtain its \emph{stub}.
Let $\Sfamily=\{R_i\in\R:E_i\ne\emptyset\}$ be the family of
\emph{survivors}. We first construct a graph $C$ on $\Sfamily$ such that,
for every nonempty open-cell range $H$, $C[H\cap\Sfamily]$ is connected.
We then add vertices for the rectangles with empty stubs. We label the vertex corresponding to $R_i$ by its index $i$.
For use in the later implementation, write
$S=\{i:R_i\in\Sfamily\}$ for the corresponding index set.

\begin{figure}[!tbp]
\centering
\figurewithalt{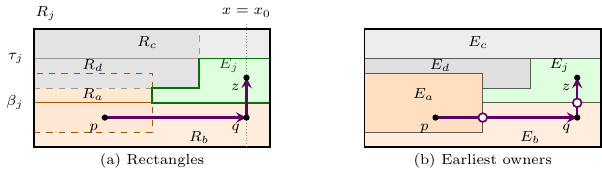}{Two views of the same rectangle show a path from a point to its surviving stub. The path moves right past the short predecessors and then up through a bottom cap. The visited owners a, b, and j form a path in the contact graph.}
\caption{The bottom-cap case of \Cref{lem:label-access}, clipped to $R_j$, with $a<b<c<d<j$ and $H=\{R_a,R_b,R_j\}$. The gray rectangles miss $p$. The path turns past $R_a,R_d$ and stops below $R_c$. Its owners are $a,b,j$; white circles mark contacts $ab,bj$.}
\label{fig:label-access}
\end{figure}

Fix a rectangle $R_i\in\R$.  A predecessor $R_k$ is \emph{short} for $R_i$ if
$r_{R_k}<r_{R_i}$ and \emph{long} if $r_{R_k}>r_{R_i}$.  If a long
predecessor intersects $R_i$, then
$X(R_i)\subset\interior X(R_k)$.  The non-piercing condition~\Cref{obs:opposite-nesting} excludes
$Y(R_k)\subset\interior Y(R_i)$. Hence, $R_k$ either contains $R_i$ or
meets $R_i$ in exactly one full-width bottom or top cap. Below, we define $\beta_i$ and $\tau_i$ to
be respectively, the top side of the highest bottom cap, and the bottom
side of the lowest top cap. See \Cref{fig:label-access}(a). Thus,

\begin{align}
 \beta_i&=\max\Bigl(\{b_{R_i}\}\cup
   \{t_{R_k}:k<i,\ r_{R_k}>r_{R_i},\
      b_{R_k}<b_{R_i}<t_{R_k}<t_{R_i}\}\Bigr),\label{eq:beta}\\
 \tau_i&=\min\Bigl(\{t_{R_i}\}\cup
   \{b_{R_k}:k<i,\ r_{R_k}>r_{R_i},\
      b_{R_i}<b_{R_k}<t_{R_i}<t_{R_k}\}\Bigr).\label{eq:tau}
\end{align}

For each rectangle $R_i$, fix a \emph{safe abscissa} $x_i^*<r_{R_i}$ to
the right of $\ell_{R_i}$ and of the right sides of all its short predecessors.
Choose $x_i^*$ distinct from all vertical-side coordinates. No short predecessor meets the safe vertical line
$x=x_i^*$. When no predecessor contains $R_i$ and $\beta_i<\tau_i$, its subsegment
$\{x_i^*\}\times(\beta_i,\tau_i)$ is the \emph{spine} of $E_i$.
General position ensures $\beta_i\ne\tau_i$.

\begin{lemma}[Connected-removal lemma]
\label{lem:connected-removal}
If a predecessor contains $R_i$, then $E_i=\emptyset$. Otherwise, precisely
one of the following holds: either $(i)$ $\beta_i>\tau_i$ and
$E_i=\emptyset$, or $(ii)$ $\beta_i<\tau_i$ and $E_i$ is nonempty, path connected, and
       rightward monotone: its intersection with every horizontal line is
       empty or an interval ending at $r_{R_i}$.
In case~$(ii)$, $E_i$ contains a vertical spine joining every nonempty
horizontal section of $E_i$.
\end{lemma}

Let $C$ be the contact graph of the survivor stubs. Its planarity is an immediate
consequence of \Cref{lem:touching,lem:connected-removal}.

\begin{lemma}[Label-sensitive access]
\label{lem:label-access}
$C$ is a dual support with respect to $\Sfamily$. That is,
for every nonempty open-cell range $H=\R(p)$, $H\cap \Sfamily$ is nonempty and
$C[H\cap \Sfamily]$ is connected.
\end{lemma}
\begin{proof}
Fix the range $H$ and choose a representative point $p$ in its
open arrangement cell, with neither coordinate equal to a rectangle-side
coordinate.
Let $a$ be the smallest index such that $R_a\in H$.  The point $p$ is in
$\interior R_a$ and no predecessor of $R_a$ contains it. Thus, $E_a\neq\emptyset$
and $p\in E_a$. Thus, $R_a\in H\cap \Sfamily$.
We will show that each $R_j\in H\cap \Sfamily$ has a path in $C$ to $R_a$
restricted only to vertices corresponding to rectangles that all contain $p$.
Consider an arbitrary survivor $R_j\in H$. Let $A_j$ be the set of predecessors of $j$
that do not contain $p$, i.e., $
A_j=\{k<j:p\notin R_k\}
$.
We construct an `L'-shaped curve $\pi$. See \Cref{fig:label-access}.

\smallskip\noindent
\emph{The horizontal leg.}
Set $x_0=\max\{p_x,x_j^*\}$, using the safe abscissa. Then $p_x\le x_0<r_{R_j}$. Let $q=(x_0,p_y)$.  The horizontal segment $pq$ lies in
$\interior R_j$.
Suppose a predecessor $R_k$ meets this segment at $(x,p_y)$.
Its left side is to the left of that of $R_j$, so
$\ell_{R_k}<\ell_{R_j}<p_x\le x\le r_{R_k}$,
and $p_y\in Y(R_k)$.  These inequalities imply $p\in R_k$.
Thus every predecessor met by $pq$ belongs to $H$.

\smallskip\noindent
\emph{The vertical leg.}
If $q\in E_j$, the horizontal leg suffices.
Otherwise a predecessor of $R_j$ covers $q$.  Since no short predecessor reaches the
line $x=x_0$, only long predecessors of $R_j$ cover $q$. Since $j$
survives, no predecessor contains $R_j$, so each such predecessor is a cap. Since $j$ survives, by~\Cref{lem:connected-removal},
$\beta_j<\tau_j$.  Hence $p_y$ is either below $\beta_j$ or above
$\tau_j$.
Choose $y^*\in(\beta_j,\tau_j)$, and let $z=(x_0,y^*)$.
If $p_y<\beta_j$, as in
\Cref{fig:label-access}, move upward from $q$ to $z$.
Every bottom cap starts below $b_{R_j}<p_y$, so any bottom cap
met on this upward leg already contains $q$. No top cap is met,
because $y^*<\tau_j$ is below every top cap.
If $p_y>\tau_j$, move downwards from $q$ to $z$ instead.
Every top cap ends above $t_{R_j}>p_y$, so any top cap met on
this downward leg already contains $q$. No bottom cap is met,
because $y^*>\beta_j$ is above every bottom cap.
In either case, each predecessor met on the vertical leg contains
$q$ and therefore contains $p$ by the horizontal-leg argument.
Since $y^*\in (\beta_j,\tau_j)$, it follows that $z\in E_j$.
We have therefore obtained
a curve $\pi$ from $p\in E_a$ to $E_j$ contained in
$
   \interior R_j\setminus\bigcup_{k\in A_j}R_k
$.

\smallskip\noindent
\emph{Read the owner labels along the path.}
Every point of $\pi$ lies in $R_j$, so the earliest owner of a point on $\pi$
has index at
most $j$.  If an owner has index smaller than $j$, the first
two steps show that its rectangle contains $p$, and hence belongs to
$H$.
On every open subarc of $\pi$ between boundary crossings, the owner has a
nonempty stub and is therefore a survivor in $H$. Whenever the owner changes from $u$
to $v$, the crossing lies in the relative interior of a
boundary side.  A small box around it has owner $u$ on one side and
owner $v$ on the other.  The stubs $E_u,E_v$ share a
nondegenerate boundary arc, so $uv\in E(C)$.
Reading the successive distinct labels gives a finite walk in
$C[H\cap \Sfamily]$, starting at $a$ and ending at $j$.
Deleting closed sub-walks gives an $a$--$j$ path.  Since every survivor
$R_j\in H$ can be connected to $a$ this way, $C[H\cap \Sfamily]$ is connected.
\end{proof}

\smallskip\noindent{\bf Empty stubs.}
If $E_j$ is empty, the predecessors cover $R_j$. We must still attach $j$
to the support so that every point of $R_j$ belongs to one of its neighbors.
The horizontal side coordinates partition the heights into elementary open slabs.
On each slab inside $Y(R_j)$, the predecessor whose right side is farthest right
\emph{wins} the slab, and its index is the \emph{frontier label}.
The winner extends past the right side of $R_j$, since otherwise a strip just
inside that side would be uncovered. It starts to the left of $R_j$, so it spans
the full width of $R_j$. By non-piercing it is a bottom cap, a container, or a top cap.
The winner is also a survivor: just inside its right side there is an open box
in the slab beyond the right sides of all other predecessors crossing the slab.

\begin{lemma}[Frontier selection for empty stubs]
\label{lem:empty-ear}
If $E_j=\emptyset$, each frontier label over $Y(R_j)$ is a bottom cap, a container, or a top cap. These types occur in that order from bottom to top, with some types possibly absent.
If a containing rectangle attains the frontier, it is a survivor.
Otherwise the bottom and top labels $b(j),t(j)$ immediately below and
above the unique change of type are survivors with
$b(j)t(j)\in E(C)$ and $R_j\subseteq R_{b(j)}\cup R_{t(j)}$.
\end{lemma}

Move a horizontal line upward through $R_j$. Bottom caps can only drop out,
top caps can only enter, and containers remain throughout. Thus the farthest
right side among bottom caps can only move left, and that among top caps can
only move right. Several bottom caps may win in succession. If no container
wins, a bottom cap wins at the bottom and a top cap at the top, with just one
switch between the two types. At the switch height $\eta$, the bottom winner
$R_u$ covers $R_j$ up to $\eta$ and the top winner $R_v$ covers it from $\eta$
upward. Together they cover $R_j$. At this switch either $R_u$ ends or $R_v$ starts, since their right
sides are fixed. If $R_u$ ends, then $R_v$ spans both adjacent slabs and
$r_{R_v}<r_{R_u}$. By general position every third predecessor present near
$\eta$ spans both slabs, so its right side lies to the left of $r_{R_v}$,
the winning right side above $\eta$. In a small box about $(r_{R_v},\eta)$,
$R_u$ occupies the lower half and $R_v$ the left half. The earlier rectangle
owns the overlap. Their stubs therefore touch along a horizontal segment if
$u<v$, or a vertical segment if $v<u$. If $R_v$ starts at $\eta$, the same
argument uses a box about $(r_{R_u},\eta)$, with $R_u$ on the left and $R_v$
above.

For an empty stub $E_j$, add $j$ as a leaf adjacent to a winning
container if one exists. Otherwise add $j$ adjacent to both $b(j)$ and
$t(j)$, its \emph{ear neighbors}. One edge suffices in the leaf case because the container contains every point
of $R_j$. In the two-cap case each point of $R_j$ belongs to at least one ear
neighbor, and the path $b(j),j,t(j)$ can be drawn alongside the existing edge
$b(j)t(j)$. Denote the resulting graph by $G^*$.

\begin{theorem}[Dual support]
\label{thm:core-support}
The graph $G^*$ is a plane dual support for
$\R$, simultaneously for all points of $\Rtwo$.
\end{theorem}
\begin{proof}
Fix a nonempty range $H=\R(p)$. It suffices to consider its open-cell representative.
By \Cref{lem:label-access},
$C[H\cap\Sfamily]$ is nonempty and connected.
For each $R_j\in H\setminus\Sfamily$, the container or the two ear neighbors
given by \Cref{lem:empty-ear} cover $R_j$. At least one of these
neighbors also belongs to $H\cap\Sfamily$. A new edge therefore
attaches $j$ to the connected survivor graph within $H$. Thus
$G^*[H]$ is connected.

Fix a plane embedding of $C$.
Choose disjoint small disks about its vertices and thin, internally
disjoint tubes along its edges outside those disks. For each ear $j$, in the tube corresponding to the edge between
its ear neighbors $b(j),t(j)$, add a curve
between $b(j)$ and $t(j)$ internally disjoint from the drawn
edge between them. If several ears
use the same edge, draw these curves in parallel. Subdivide each curve
and place the vertex corresponding to $j$ at the subdivision point.
Draw each leaf in the disk about its neighbor. This gives a plane
embedding of $G^*$.
\end{proof}

\smallskip\noindent{\bf Handling containments.} Alternatively, a containment-free planar dual support can be turned into a planar dual support
for rectangles with containments.
Let $\mathcal M$ be the family of all inclusion-maximal members of $\R$.
For each rectangle $R$
outside $\mathcal M$, choose a \emph{parent} $M(R)$ in $\mathcal{M}$ containing $R$.
\hide{
\begin{lemma}
 \label{lem:containment-leaves}
If $G^*_{\mathcal M}$ is a planar dual support for $\mathcal M$, then
$
 G^*=G^*_{\mathcal M}\cup\{RM(R):R\in\R\setminus\mathcal M\}
$
is a planar dual support for $\R$.
\end{lemma}
}

The proof of~\Cref{thm:main} follows. The running time and space bounds follow from the description
of the implementation in Section~\ref{sec:implementation}.

\section{Construction of an Intersection Support: Proof of Theorem~\ref{thm:intersection-main}}
\label{sec:intersection-extension}

Let $\R$ and $\Bfamily$ be two non-piercing rectangle families, 
and let $N=|\R|+|\Bfamily|$. We assume that
the combined family is in general position, and each color is separately
non-piercing. A red rectangle and a blue rectangle however, 
may pierce one another.

\smallskip\noindent{\bf The algorithm.}
Suppose for each rectangle $R\in\R$ meeting the blue union that
$R\cap\bigcup\B_R$ is connected. Then a dual support on $\B$ is also
an intersection support with respect to $\R$: the clipped rectangles
have a connected intersection graph, and a dual range at each overlap
connects the two blue rectangles inside $\B_R$. However, this may not
be the case. We therefore start with a primal support
with respect to $\R$ on a carefully chosen set of points, and then use this
graph along with a dual support on $\B$ to obtain an intersection support.
Empty ranges need no edges. A single red rectangle needs only a star on its blue neighbors.

\begin{enumerate}
\item \emph{Choose witnesses and construct the primal graph.}  
Let $\mathcal M=\{B_1,\ldots,B_m\}$ be the inclusion-maximal blue
rectangles in left-side order. For each remaining blue rectangle record
a maximal container. Select a witness set $W$ of size $O(N)$ for $\R,\mathcal M$
and construct a primal support $G$ on $W$ w.r.t. $\R$ using~\Cref{thm:primal-pal}.
 
\item \emph{Construct the transition graph.}
Place an interior \emph{visit vertex} and subdivide
the edges of $G$ across the boundaries of the blue rectangles. 
The resulting subdivision $J$ is the \emph{transition graph}.
Let $E_i=\interior B_i\setminus\bigcup_{k<i}B_k$ be the stubs of the rectangles in $\mathcal M$.
Label each vertex of $J$ by its owner, i.e., the leftmost rectangle containing it.

\item \emph{Construct the dual support.}
Let $S=\{i:E_i\ne\varnothing\}$ and $\Sfamily=\{B_i:i\in S\}$ be the survivors.
Let $C$ be the contact graph of their stubs. By~\Cref{lem:label-access},
$C$ is a dual support on $\Sfamily$.

\item \emph{Construct the intersection support.}
Form the \emph{owner graph} $J_S$ on $S$, obtained by replacing each edge of $J$
by the pair of its endpoint owners, deleting loops and duplicate edges. Let
$D=(S,E(C)\cup E(J_S))$ be the \emph{survivor graph}.
Thus, $D$ has one vertex per nonempty stub. We will show that $D$ is
a planar intersection support on $\Sfamily$. Finally,
we add the empty-stub rectangles in $\mathcal M$ as in the dual support
and attach the remaining blue rectangles to their maximal containers.
\end{enumerate}

\smallskip\noindent{\bf Choosing Witnesses and the Primal Support.}
We use $G$ to also denote its drawing, and denote below $G[W\cap R]$ by $G_R$. We say that $G_R$ meets a blue rectangle $B$ intersecting $R$ if
$G_R\cap\interior B\ne\varnothing$.
The intersection may occur
along an edge, and not necessarily contain a witness point. 
To show this, we crucially use the fact that the edges of $G_R$
lie entirely in $R$ for each $R\in\R$, a fact guaranteed by the primal support
$G$ obtained by Theorem~\ref{thm:primal-pal}.

\begin{lemma}[Linear witness set]
\label{lem:linear-witness-set}
Let $\R$ and $\Bfamily$ be two rectangle families in combined
general position. There is a set
$W\subseteq\interior(\bigcup\Bfamily)$ of at most
$4|\Bfamily|+8|\R|$ points such that $W$ and $\R\cup\Bfamily$
are in combined general position and the following holds.
Let $G$ be a drawn primal support on $W$ with respect to $\R$,
with every edge of $G_R=G[W\cap R]$ lying entirely in $R$ for
each $R\in\R$. Then $G_R$ meets the interior of every
$B\in\Bfamily$ intersecting $R$.
\end{lemma}
\begin{proof}[Proof (Sketch)]
Select the following preliminary point occurrences:
$(i)$ the four corners of each blue rectangle;
$(ii)$ every red corner covered by the blue union; and
$(iii)$, for each red rectangle $R$ meeting the blue union, four
points $q_R^-,\allowbreak q_R^+,\allowbreak q_R^\ell,\allowbreak q_R^r$ in
$R\cap\bigcup\Bfamily$ attaining its lowest, highest, leftmost,
and rightmost coordinates, respectively.
We retain separate occurrences when two selections coincide.

Thus, every point of $R\cap\bigcup\Bfamily$ lies on or above the
horizontal line through $q_R^-$, on or below that through $q_R^+$,
and between the vertical lines through $q_R^\ell$ and $q_R^r$.
Perturb the points slightly to the interior of the rectangles to obtain
$W$, moving inward at each incident side and preserving strict point--side
comparisons and choosing distinct coordinates. If $B$ or $R$ contains a vertex of the other, the perturbed
corner lies in both interiors. Otherwise, $B$ pierces $R$ either horizontally
or vertically. Since $G_R$ is connected with edges in $R$, a path between
the perturbed $q_R^-,q_R^+$ meets a horizontal band. For a vertical band,
use $q_R^\ell,q_R^r$.
\end{proof}

\smallskip\noindent{\bf Construction of the intersection support.} Let $E_i$ be the stubs of the blue rectangles in $\mathcal M$.
The crossings with boundaries of rectangles in $\mathcal M$ partition each
original `L'-edge of $G$ into open portions. Place a \emph{visit vertex}
inside every portion covered by a blue rectangle and subdivide at these vertices.
The resulting graph $J$ is the transition graph. 
Label every witness and visit vertex by the unique stub containing it.
Note that we do not explicitly construct this graph
in the implementation of the algorithm.

Every witness and visit vertex belongs to a unique stub, since the stubs are internally pairwise disjoint,
witnesses and visit vertices lie in the blue union and avoid all blue boundaries. 
Note that while the witness set $W$ was chosen so that for each $R\in\R$, $G_R$ meets all blue
rectangles in $\mathcal M$ intersecting $R$, it is not true that $G$ meets the stubs
of the rectangles in $\mathcal M$ intersecting $R$. 

\begin{figure}[!htbp]
\centering
\figurewithalt{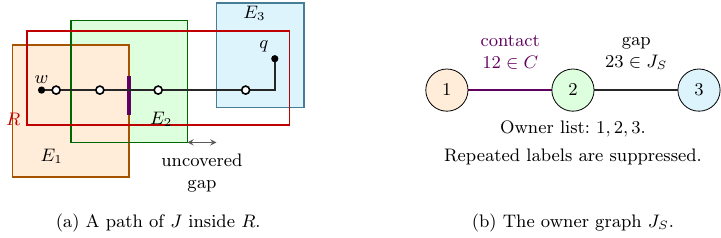}{A subdivided L-shaped edge visits blue stubs 1, 2, and 3 inside one red rectangle. Stubs 1 and 2 touch. The path reaches stub 3 across an uncovered gap. The resulting owner graph contains the path from 1 through 2 to 3.}
\caption{From a subdivided primal edge in $J$ to a walk in $J_S$. Black
filled dots are witness endpoints, and open dots are visit vertices
in the covered portions between blue-boundary crossings.
Reading the owner labels and suppressing repetitions produces
the walk $1,2,3$ in $J_S$,
whose labels all meet $R$. The transition $12$ is a contact in $C$.
The transition $23$ crosses an uncovered gap and comes from $J_S$.
Other witnesses and edges are omitted; graph vertex positions
are schematic.}
\label{fig:intersection-owner-walk}
\end{figure}

We now define the \emph{owner graph} $J_S$. The graph $J_S$ has vertex set $S$:
replace each edge of $J$
by the pair of its endpoint owners, deleting loops and duplicate edges.
Retain unused survivor labels as isolated vertices.
\Cref{fig:intersection-owner-walk} traces the owner sequence along a primal
edge that crosses a gap in the blue union.

Let $C$ be the contact graph of the surviving stubs in $\mathcal M$. 
The \emph{survivor graph} $D$ has one vertex for each nonempty stub, and is
defined as $D=(S,E(C)\cup E(J_S))$. We
prove planarity of $D$ first, and then connectivity of its induced red ranges in
\Cref{lem:intersection-survivor-connectivity}.

\begin{lemma}
\label{lem:intersection-quotient-planarity}
The graph $D$ is planar.
\end{lemma}

\begin{proof}
Consider the contact graph $C$ on the survivors $\mathcal S$. Separate coincident incident arms in the primal drawing, preserving the order of stub visits.
For each edge $ij\in C$, choose a \emph{boundary anchor}
$a_{ij}\in\partial E_i\cap\partial E_j$ in the relative interior of
a shared boundary arc, away from $J$ and all other stub
boundaries. Such a choice is possible because the boundaries are
polygonal and $J$ meets them in only finitely many transverse crossings.
Choose mutually disjoint small disks around these anchors, avoiding
$J$ and all other stubs. In the disk about $a_{ij}$, draw a
\emph{contact connector} crossing the shared arc at $a_{ij}$, with
one endpoint in $E_i$ and the other in $E_j$.

For each $E_i$, collect all witnesses $W\cap E_i$, all visit vertices
in $E_i$, and all contact-connector endpoints in $E_i$.
If this set is empty, the label $i$ is isolated in both $C$ and $J_S$.
Set it aside and restore it as an isolated vertex at the end.
Otherwise, join these points by an embedded finite tree $T_i$ inside
the open connected stub $E_i$, allowing a singleton tree.
Choose the trees in general position with respect to the drawing and
subdivide at their intersections with its arcs. Contract the pairwise
disjoint trees to their labels. Each connector gives its edge of $C$.
Each original edge of $J$ meets the trees in its owner order. Every stub visit contains a visit vertex on its tree, and extra encounters
only repeat that owner.
Suppress the remaining unlabeled degree-two vertices. After consecutive repetitions are
suppressed, these chains give exactly the edges of $J_S$.
Removing all loops and duplicate edges and retaining all isolated survivor
labels therefore gives exactly $D$. This proves planarity.
\end{proof}

\begin{figure}[!htbp]
\centering
\figurewithalt{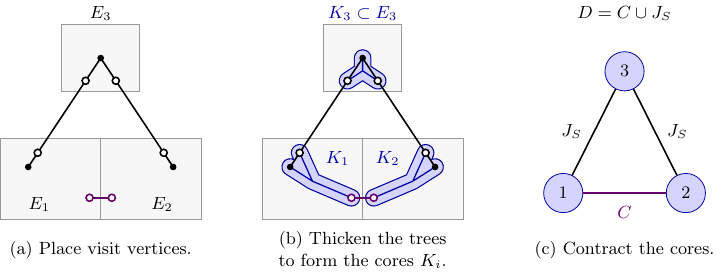}{Three stubs contain two primal edges meeting in stub 3 and a contact connector between stubs 1 and 2. Inside each stub, a tree joins its witnesses, visit vertices, and connector endpoints. Contracting the three trees gives a triangle with transition edges 13 and 32 and contact edge 12.}
\caption{One plane drawing for the edges of $C$ and $J_S$.
(a) Black arcs are primal edges. Filled dots are witnesses,
open black circles are visit vertices, and the violet segment is a
contact connector. (b) Each blue tree joins the marked points in its
stub. The pale bands $K_i$ are disjoint neighborhoods of the trees.
(c) Contracting each tree to its label gives the two black transition
edges and the violet contact edge.}
\label{fig:intersection-coexistence}
\end{figure}

\Cref{fig:intersection-coexistence} illustrates the contractions.
In this example the transitions through $E_3$ supply the edges $13$ and $32$.
The shared boundary of $E_1$ and $E_2$ supplies the third edge, $12$.

\smallskip\noindent{\bf Correctness of the final support.} For each red rectangle $R$ meeting the blue union, let $J_R$ be the
subdivision of $G_R$ inherited from $J$. It is connected. Reading its owner
labels gives a connected subgraph of $J_S$.
A surviving blue rectangle meeting $R$ need not occur as one of these labels,
but it contains a labeled vertex of $J_R$. The edges of $C$ come to our rescue.

\begin{lemma}
\label{lem:intersection-survivor-connectivity}
For every red rectangle $R\in\R$ meeting the blue union, let
$
 S_R=\{i\in S:B_i\cap R\ne\varnothing\}$.
Then $S_R$ is nonempty and $D[S_R]$ is connected.
\end{lemma}
\begin{proof}[Proof (Sketch)]
Fix a rectangle $R\in\R$. The drawing of $G_R$ meets the
interior of each blue rectangle intersecting $R$ in $\mathcal M$, and the graph
$J_R$ has a vertex in its intersection. Consider such a blue
rectangle $B_i$ with $E_i\neq\emptyset$ 
and a vertex $v$ of $J_R$ in its intersection with $R$. 
However, its stub $E_i$ need not contain $v$.
Suppose the owner of $v$ is $B_j$, with stub $E_j$. Then,
$B_j$ also intersects $R$. 
By the dual support property of $C$, $j$ and $i$ are connected in $C$ through
surviving rectangles containing $v$. Since $v\in R$, this path stays in $S_R$.
\end{proof}

As in the dual support, adding edges from the blue rectangles with empty stubs
in $\mathcal M$ to their ear neighbors and from the contained rectangles to
their parents yields an intersection support on $\B$. A restored rectangle
meeting $R$ shares a point of $R$ with one of its neighbors.

\begin{theorem}
\label{thm:intersection-correctness}
The algorithm above produces a planar support $\tilde{G}$
for the intersection hypergraph on $\Bfamily$.
\end{theorem}

The claimed running times and space bounds follow from the implementation in Section~\ref{sec:implementation}.

\section{Implementation}
\label{sec:implementation}
The implementation of the algorithms utilizes orthogonal range queries,
a lazy segment tree, and sorting~\cite{deBerg2008,Laaksonen2017}.
Neither construction requires the full rectangle arrangement or a complete list of red--blue incidences.

To identify survivors and selected contacts, we use a lazy segment tree over elementary horizontal
slabs, tracking the current frontier (the maximum right-side extent and its corresponding
rectangle label during a sweep).
For an empty stub we binary-search the slabs for
the first frontier label that is not a bottom cap (\Cref{lem:empty-ear}).
Each of the $O(\log n)$ slab queries takes $O(\log n)$ time.
Overwritten frontier runs are reported only linearly many times, giving
$O(n\log^2 n)$ time and $O(n)$ space, including containments.

To obtain a containment-free set of blue rectangles, we map rectangles to points in $\mathbb{R}^4$ and
use four-dimensional dominance queries. We record a maximal container for each remaining rectangle.
The intersection construction first computes a linear witness set using
four-dimensional range queries and constructs its primal support. Batched offline, the
containment and witness queries take $O(N\log^3 N)$ time and $O(N)$ working space. The primal construction uses $O(N\log^2 N)$ time and $O(N\log N)$ space
\cite{pal2024,brodalTsakalidis2011}.

A sweep then obtains the required owner pairs without explicitly
subdividing all crossings: overwritten frontier runs are reported only
linearly many times, and the linear complexity of the blue union gives
linearly many gap lifetimes. Queries on the primal arms and bends, with
each crossed vertical gap reported at most once per lifetime, and the
empty-stub searches take $O(N\log^2 N)$ additional time. A linear-time
algorithm gives a plane embedding~\cite{boyerMyrvold2004}. Thus containment
removal and witness construction dominate the running time, giving
$O(N\log^3 N)$ time and $O(N\log N)$ space.

\paragraph*{Acknowledgments.} The authors thank the reviewers for detailed reading of the paper, and for detailed comments that (hopefully)
improved the presentation.

\paragraph*{Disclosure of Interests.} The authors have no competing interests to declare that are relevant to this article.

\bibliographystyle{splncs04}
\bibliography{refs}

\end{document}